# Performance Evaluation of Machine Learning Methods for Forecasting the Daily Energy Yield of a Solar Power Plant Based on Meteorological Parameters

[1]Mehmet BULUT, *Member TCEE*

***Abstract*—Due to the rapid increase in intermittent and fluctuating power generation within electrical systems, it has become essential to maintain a balance between production and consumption, and to ensure that both are predictable. This, in turn, requires that power generation be forecast with a high degree of accuracy. In this context, predicting the electricity yield from solar power plants—a form of intermittent generation—is of great importance. Meteorological parameters are the primary factors influencing electricity production in a solar power plant; however, weather conditions such as cloud cover, temperature, and pressure introduce significant uncertainties into solar energy forecasting. Regarding the input parameters for a forecasting system, both local weather conditions and historical photovoltaic (PV) output data are highly valuable. The inputs utilized in these forecasting models include actual electricity consumption, temperature, other relevant meteorological factors, solar radiation (daily sunshine duration), and calendar data. This study evaluates the performance of three different multi-input, single-output artificial neural network models designed to predict the daily yield of a specific solar power plant in Türkiye. The dataset used for forecasting is based on the plant’s historical production figures, as well as environmental and meteorological factors. While the results indicate that the Levenberg-Marquardt (LM) algorithm performs better in terms of overall prediction, the Bayesian Regularization (BR) algorithm—when assessed based on test performance ($R = 0.8126$)—demonstrates a more balanced and stable generalization capability when applied to new, unseen data.**

## I. INTRODUCTION

RENEWABLE energy sources—including solar energy—are the only energy sources that should be developed, as they are virtually inexhaustible, help limit the use of fossil fuels, and are environmentally compatible, thereby preventing pollution. Among all renewable energy sources, the sun is the most significant one utilized directly by humans. The sustainability of material and energy flows on Earth is made possible by solar energy. As the primary source for many other natural energy resources, solar energy is used directly for purposes such as heating and electricity generation. Because it is a clean energy source, solar energy stands out as a key alternative to fossil fuels. An assessment of the environmental impacts of solar power plants reveals that they have a high impact on land use, a moderate carbon footprint and greenhouse gas effect, and a very low impact on air pollution [1]. Given its potential and ease of use, solar energy holds the most advantageous position among all renewable energy sources. Solar power plants are categorized into two types: photovoltaic (PV) systems and concentrated solar power (CSP) systems [2], [3]. Solar-based heat and power plants, which rely entirely on renewable resources, offer the potential to utilize locally available, free energy sources while reducing the consumption of fossil fuels [4]. In a photovoltaic (PV) system, solar radiation is captured by panels and converted into direct current (DC) electricity. Subsequently, this energy is processed through appropriate equipment and converted into alternating current (AC), making it suitable for use across the power grid. In thermal systems, sunlight is reflected onto specific points with the aid of special mirrors, and fluids—such as oil or water—are heated to generate kinetic energy, which is then converted into mechanical energy [5].

Solar energy, a key renewable energy source, is set to play an increasingly important role in meeting energy demands, as it can be converted directly into electrical energy using photovoltaic (PV) panels. The vast majority of solar power plants worldwide are PV-based, as they offer distinct advantages in terms of both ease of installation and electricity generation. In PV solar power plants, solar radiation serves as the input, while electrical energy is the output. During the electricity generation process, these plants are subject to various meteorological factors that can affect their performance and lead to energy losses. The optimal installation of a PV power plant depends on its geographical location, which dictates factors such as solar radiation levels, latitude, longitude, tilt

M. Bulut was with Atılım University, Ankara, Türkiye. Received his bachelor degree and master degree in electrical & electronic engineering and the Ph.D degree in Electrical Engineering at Yildiz Technical University, Turkey, 2001.

He currently serves as Counsellor for General Management at the Electricity Generation Co., (EUAS), Türkiye. He is member of Turkish Chamber of Electrical Engineers (TCEE) angle, and orientation. Furthermore, the power efficiency and conversion performance of a PV panel are influenced by a range of environmental parameters [6]. The power output of a solar cell is directly proportional to the level of solar radiation; higher radiation in a given area allows for greater power extraction from the solar cell. Additionally, the temperature of a solar cell affects its efficiency—as the temperature rises, the efficiency of the solar cell decreases [7].

With the increasing prevalence of emerging technologies and a growing reliance on renewable energy sources, accurate energy forecasting has become increasingly important for effective electrical grid management. Short-term energy forecasting is vital for solar power plants; precise generation forecasts are essential for meeting production commitments and for future planning. The inputs used in forecasting models include actual electricity consumption, temperature, other relevant meteorological factors, solar radiation (daily sunshine duration), and calendar data. Bugała et al. presented the use of both classical statistical methods and neural network-based modeling for the short-term forecasting of electrical energy generated via photovoltaic conversion at a solar power plant. The input parameters required for their proposed artificial neural network (ANN) model include the number of sunny hours, day length, atmospheric pressure, maximum air temperature, daily solar irradiation, and cloud cover [8]. Keyong et al. introduced a novel ultra-short-term photovoltaic power forecasting model based on ground-based cloud imagery. Their approach aims to improve power output forecasting for PV panels—particularly under cloudy conditions—by identifying clouds that obstruct the sun, estimating their trajectories and duration of obstruction, and extracting the dynamic characteristics of these clouds through digital image processing [9]. Rich et al. provided a comprehensive review of solar energy forecasting methodologies, covering their applications both in terms of solar resource assessment and the power output of solar power plants. Innovative future approaches that integrate sky imagery and satellite observations into a single learning framework to improve solar forecasting have been discussed [10]. Strategies have been developed to enable optimized energy management for photovoltaic (PV) power plants equipped with energy storage systems (ESS), based on forecasts of daily solar energy production. It has been highlighted that this could assist PV plant operators in estimating the ESS ratings required for their facilities, thereby allowing them to participate in electricity markets with greater reliability [11].

Studies indicate that machine learning techniques hold significant potential for improving the accuracy of photovoltaic (PV) power forecasting. However, the climatic conditions of a given location influence the optimal parameters for the models used in PV power forecasting [12][13]. In their research, Kallio and Siroux proposed using multiple linear regression (MLR) and artificial neural network (ANN) methods to predict the power output of photovoltaic (PV) panels in a solar microgrid over a 24-hour period, using 15-minute intervals. The paper concludes that accurate day-ahead forecasting of PV output is essential for the optimal control of energy flows within a solar microgrid [14][15]. Another study concludes that accurate forecasts of power generation from distributed photovoltaic systems are necessary to support grid operations and facilitate a high penetration rate of PV within the electrical grid [16]. An integrated artificial intelligence-based model for day-ahead PV power forecasting utilizes meteorological parameters—along with time-related variables—as potential input features. Accurate prediction of PV power output is vital for the management and planning of electrical grids, and machine learning techniques show great promise in enhancing the precision of these forecasts [17][18]. Furthermore, hybrid models based on modal reconstruction have been proposed for short-term photovoltaic power forecasting [19][20][21][22]. In one such approach, a forecasting study was conducted using adaptive linear time-series models, where statistical normalization of solar energy was achieved through the application of a clear-sky model. In addition, ensemble methods have recently been developed by researchers to enhance the performance of predictive models [23][24][25]. The use of a long short-term memory (LSTM) recurrent neural network has been proposed for the accurate forecasting of the output power of PV systems. It has been suggested that, due to their recurrent architectures and memory units, LSTM networks are capable of modeling temporal variations in PV output power [26][27].

Since solar energy is an intermittent form of energy—inherently highly dependent on climate and geography—it can lead to issues such as grid penetration challenges, voltage fluctuations, and system instability. A review of forecasting techniques for photovoltaic (PV) power reveals that, among many other parameters, factors such as weather classification must be taken into account. This is because solar irradiance is the primary determinant of PV output, making weather classification and cloud movement particularly significant [28][29]. Furthermore, a novel ultra-short-term PV power forecasting method has been employed, which utilizes satellite imagery—incorporating cloud data from neighboring sites—to improve accuracy [30]. Various techniques are used to estimate the output of photovoltaic (PV) systems based on weather forecasts and historical power measurements [31]. Approaches for PV power forecasting that leverage weather conditions or satellite imagery have also been proposed [32]. Similarly, various methods for predicting the output of photovoltaic systems—relying on weather forecasts and historical power data—have been presented [33].

In recent years, the rapid growth of variable power generation within the electrical grid—particularly from wind and solar sources—has introduced a significant new layer of uncertainty, even as load behavior remains a primary source of variability. Balancing generation and load is essential for the economic scheduling of generation units and for operations within the electricity market. Energy forecasting can help mitigate some of the challenges posed by the inherent uncertainty of these energy sources. Consequently, solar energy forecasting is receiving increasing attention from the research community. In this study, an artificial neural network model is presented for generating solar energy forecasts.

The objective of this study is to estimate the electrical energy output of a solar power plant located in western Türkiye, by taking into account the facility's historical production data alongside various environmental and meteorological factors. The environmental data—including ambient temperature, wind speed, humidity, pressure, precipitation, and cloud cover—were obtained from a meteorological station situated near the power plant site. Based on this data and historical production figures, the energy output of the solar power plant was estimated using various artificial neural network algorithms—a subset of artificial intelligence methods—and the performance of these models was subsequently evaluated.

## II. SOLAR ENERGY PRODUCTION AND POTENTIAL IN TÜRKIYE

Türkiye is a country with the potential to harness solar energy at a high and efficient level, situated between the 36°–42° north parallels and 26°–45° east meridians. Due to its geographical location, the country features regions that receive varying degrees of sunlight throughout all four seasons. A significant portion of Turkey's energy demand can be met through solar power plants established on expansive tracts of land.

By virtue of its geographical position, Turkey holds an advantageous status regarding solar energy potential; it is located within the "solar belt" and possesses substantial capacity in this field. According to the Solar Energy Potential Atlas—a study conducted by the General Directorate of Renewable Energy under the Ministry of Energy and Natural Resources—Türkiye has a solar energy potential equivalent to 56,000 MW of thermal power plant capacity[34]. Regarding regional solar irradiance, it is observed that, with the exception of the Black Sea region, it is possible to generate 1,100 kWh of energy per square meter annually. The total annual sunshine duration in Türkiye is 2,640 hours.

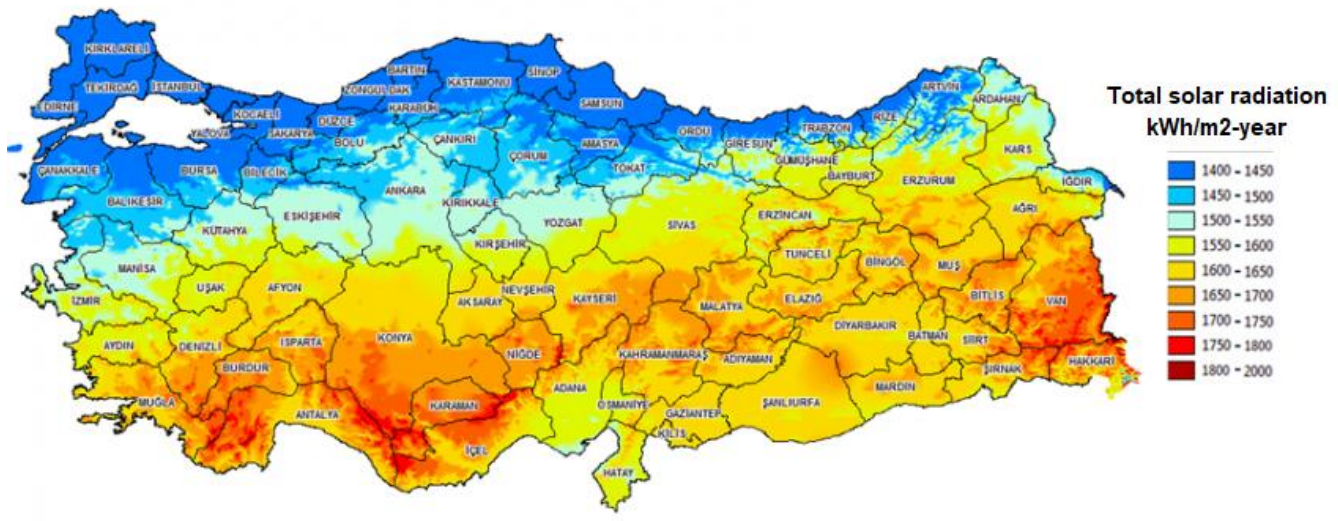

**Figure 1.** Turkey’s solar energy potantial map [34]

The values representing the potential electricity generation, based on a map of Türkiye’s solar energy potential, are presented in Figure 1.

Due to its geographical location, Turkey is among the fortunate countries in the world in terms of solar energy. Regarding its solar energy potential, Türkiye has an average daily sunshine duration of 7.5 hours and an average annual solar radiation of 1,527 $kWh/m^2$—figures that exceed those of most of Europe. Estimates suggest that Türkiye has the potential to generate 380 TWh of electricity annually from solar energy, with an installed capacity potential of approximately 56,000 MW. In the near future, it is expected that the share of electricity generated from solar energy will reach a significant portion of Türkiye’s total electricity production.

Due to numerous investments in solar power plants in recent years, total installed solar capacity has increased rapidly as shown in Figure 2. As of the end of September 2026, the installed capacity for solar energy has risen to 28,200 MW, reaching a 22.2 percent share of the total installed capacity [35].

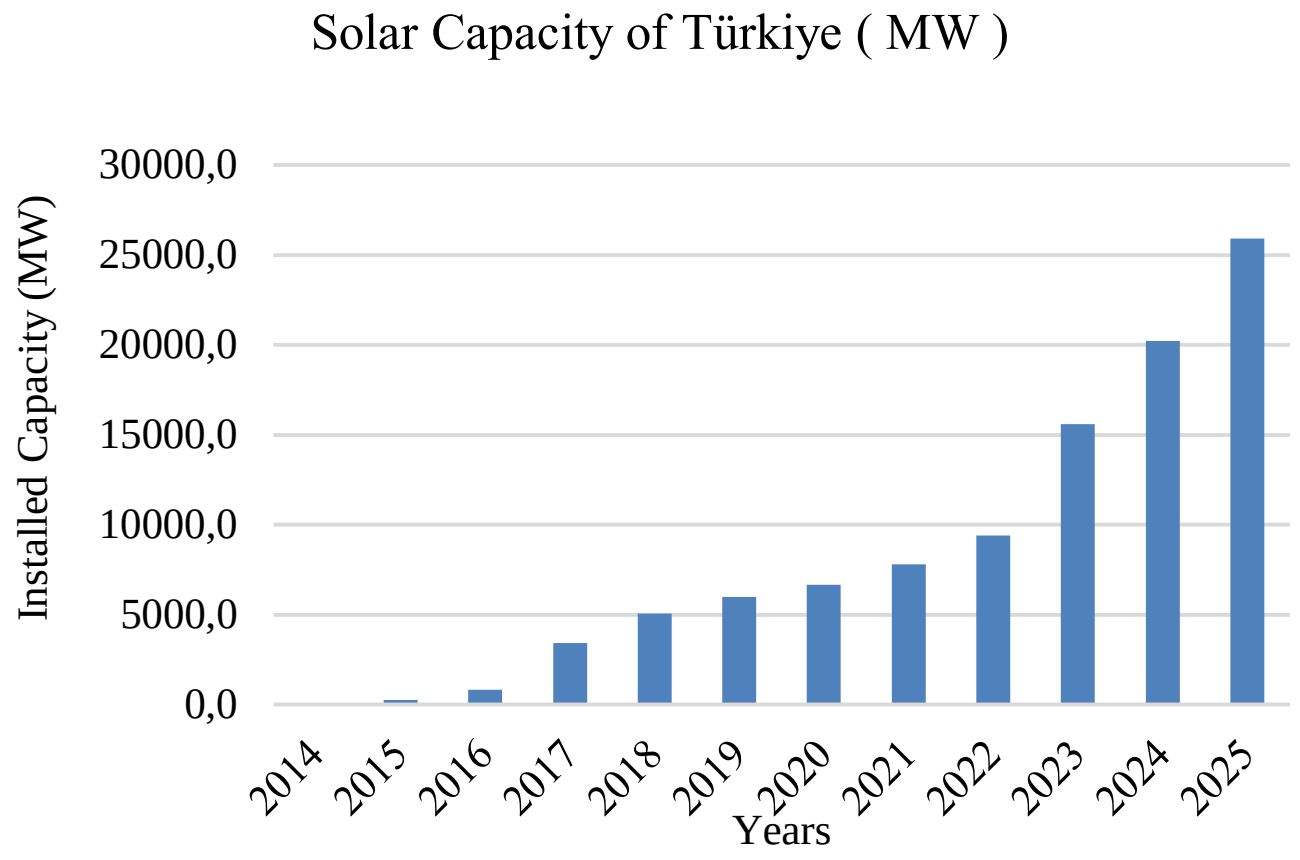

**Figure 2.** Turkey installed capacity of the electrical energy from the solar by the years [35]

## III. METHODOLOGY AND DATA SET

### *A. Effects of Meteorological Parameters*

Solar power plants are facilities designed to convert solar energy into electrical energy. These facilities capture solar energy through panels positioned on surfaces that collect sunlight. When examining the key meteorological parameters that affect the production of a solar power plant—which are addressed in this study—the following factors are considered:

**Cloud cover:** In cloudy weather, the amount of sunlight reaching the panels decreases, which can lead to a drop in power generation. Cloud shading is a primary factor causing stochastic fluctuations in the output power of photovoltaic (PV) systems; consequently, it significantly impacts ultra-short-term photovoltaic power forecasting. The extent of cloud cover has a substantial effect on a solar power plant's output. One negative consequence is a reduction in production capacity, as fewer solar rays reach the panels during cloudy conditions. As a result, energy production may decrease or even cease entirely. However, cloud cover can also have certain positive effects. For instance, while solar panels generally operate less efficiently at high temperatures, they are more likely to perform better during cloudy weather, as the temperature of the panels tends to drop.

**Humidity:** Humidity is a factor that affects the efficiency of solar panels. High humidity levels reduce solar panel performance; therefore, this factor must be taken into account when estimating energy production. In humid conditions, the refractive index of the air can change, potentially altering the direction of incoming sunlight—a phenomenon that can lead to a decrease in energy production. Humidity levels have a significant impact on the output of a solar power plant. On the positive side, high humidity can help clear dust and dirt that has accumulated on the surfaces of solar panels, which may actually enhance their efficiency. Conversely, excessive humidity can have negative effects. Solar panel performance may decline in humid environments because moisture can obstruct sunlight from reaching the panel surface, thereby negatively impacting daily energy production. Furthermore, excessive humidity can lead to the accumulation of corrosive substances that may damage the panels and shorten their operational lifespan.

**Temperature:** Daily temperature is a critical factor for solar power plants, as panel efficiency is directly linked to temperature. High temperatures mean that panels collect solar energy less efficiently; consequently, high temperatures reduce the output of solar power plants. On the other hand, lower temperatures allow solar panels to operate more efficiently, which in turn increases the energy production of solar power plants. The reduction in panel efficiency due to high temperatures is generally not constant; the extent of this loss can vary depending on the material and design of the panel. In general, however, the ideal temperature range for solar power plants is between 20 and 25 degrees Celsius. Consequently, daily temperature has a direct impact on the output of solar power plants: high temperatures reduce production, while lower temperatures increase it.

**Wind speed:** While wind speed is not a factor that inherently enhances the efficiency of solar panels, it can influence several variables—such as panel temperature, production efficiency, and the overall generation capacity of a solar power plant. In some instances, high wind speeds can lower the surface temperature of solar panels, thereby boosting their efficiency. This occurs because solar panel efficiency tends to decline as temperature rises; high temperatures increase electrical resistance, which in turn lowers efficiency. Wind facilitates the circulation of cooler air across the panel surfaces, reducing their temperature and decreasing electrical resistance. This enhances the efficiency of the solar panels, leading to higher electricity production. Conversely, excessively high wind speeds can potentially damage the panels or result in a reduction in production capacity.

**Atmospheric pressure:** Air pressure does not have a significant effect on solar panel systems; however, other factors—such as access to direct sunlight and shading—can influence the efficiency of these systems. High atmospheric pressure can affect how solar radiation is distributed...

## *B. Dataset Used*

To forecast the power generation of a solar power plant, meteorological data—such as sunshine hours, temperature, pressure, and humidity—specific to the plant's location are utilized. Generating accurate production forecasts for solar power plants is of great importance. In this study, a production forecast was developed for a power plant based on solar energy, a renewable energy source. Given the effectiveness of artificial intelligence applications—encompassing both linear and non-linear models—in making predictions, three feed-forward backpropagation methods were employed to achieve the most accurate production forecast. It was observed that the predicted power generation values (in MWh) were very close to the actual power generation values.

Energy generation forecasts are typically produced using numerical weather prediction (NWP) models. In this approach, meteorological data—such as temperature, pressure, and humidity—serve as inputs to simulate future weather conditions. Once these simulated weather forecasts are obtained, they are converted into energy generation estimates for solar and wind resources by incorporating historical production data.

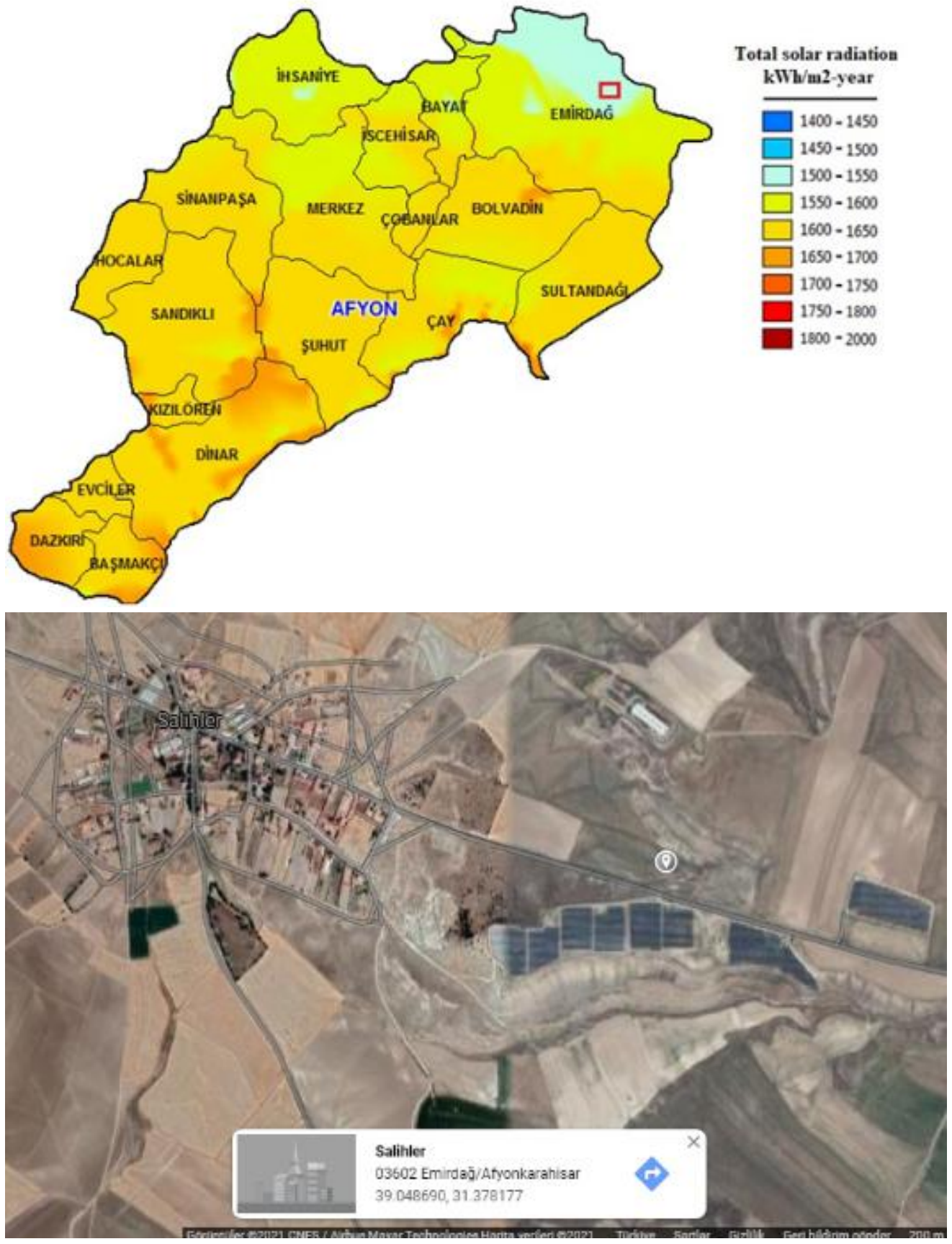

**Figure 4.** Solar radiation map of Afyon province—where the power plant site is located—and the plant's location

In the electricity generation forecasting study presented in this article, data from the meteorological station closest to a solar power plant in Afyon were used to construct the dataset, as the study relies on the production values of that specific plant. The inputs for the forecasting models include actual electricity consumption, temperature, cloud cover, humidity, other relevant meteorological factors, and calendar dates. Historical weather data for Emirdağ, obtained from the Afyonkarahisar meteorological station, were utilized [36]. The production data—covering a six-month period from January 2020 to June 2020 for a solar power plant located in western Türkiye—are analyzed in conjunction with these meteorological data.

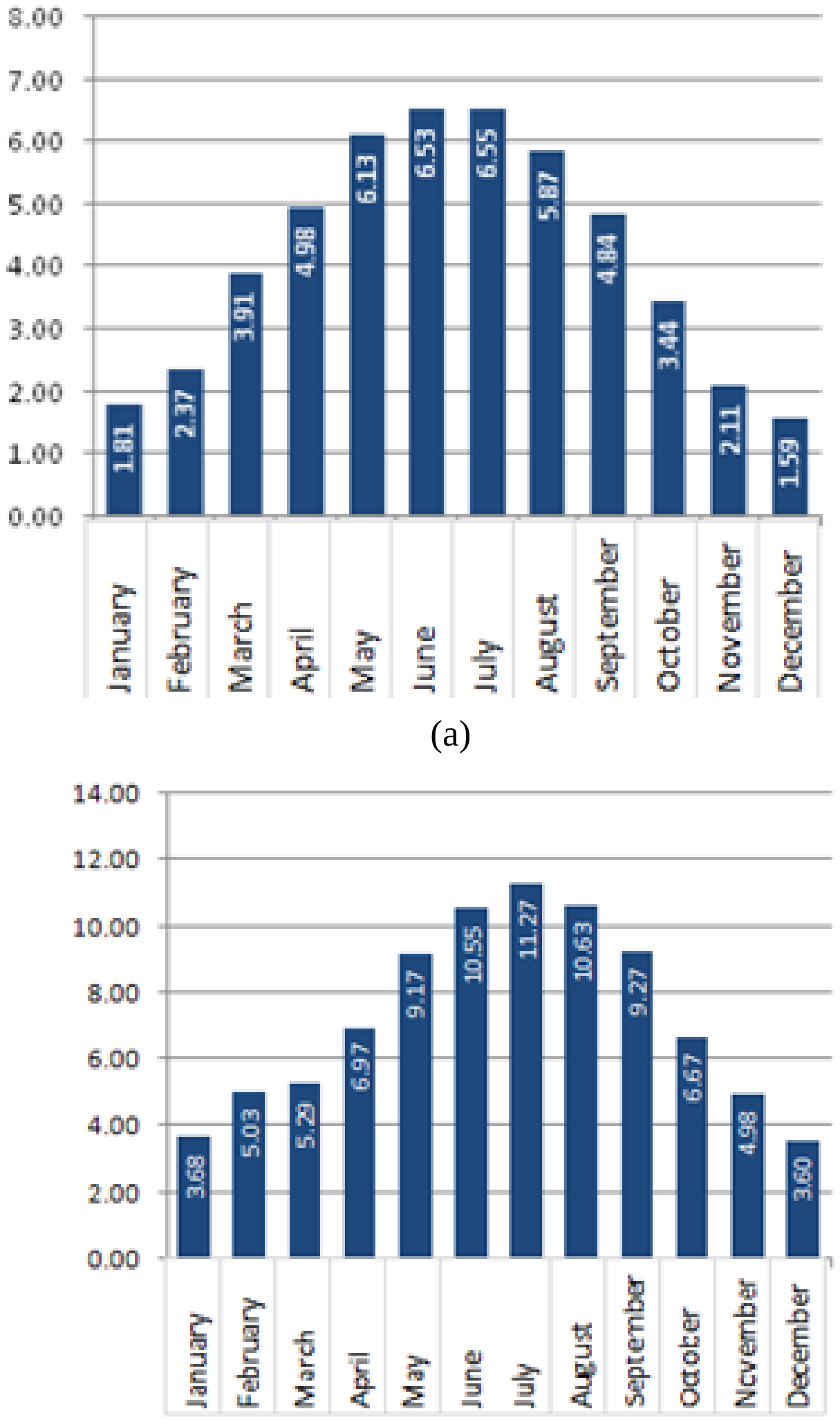

(b)

**Figure 4.** (a) Global Solar Radiation Values ($kWh/m^2$-day) and (b) Sunshine Durations (hours) for Emirdağ [34]

A dataset consisting of 180 data points—representing the daily production figures of a solar power plant over 6 months—was utilized. An input-output dataset was constructed by incorporating meteorological parameters obtained from open sources, specifically from the weather station closest to the solar power plant's location. Table 1 presents the data for the month of January, extracted from the dataset used in this study.

Although the dataset used in the study includes the maximum and minimum temperature values for the region, electricity generation from a solar power plant occurs throughout the day. In this context, considering that higher electricity output may be achieved at higher temperatures, the maximum temperature value has been used as the input temperature parameter for the prediction algorithms.

Subsequently, all data were scaled to the [0, 1] range using the Min–Max normalization method. The raw data in question were normalized to the 0–1 interval. Equation (1) was employed during the normalization process.

$$Y = (X - Xmin) / (Xmax - Xmin) \tag{1}$$

**Table 1.** Sample monthly dataset example which is used this study for January 2020

| | Max | Wind | Rain | Humidity | Cloud | Pressure | Generation |
|---|---|---|---|---|---|---|---|
| | °C | km/h | mm | % | % | mbar | kWh |
| 1.01.2020 | 1 | 11 km/h | 2.6 mm | 87,00 | 82,00 | 1021 | 4365 |
| 2.01.2020 | 0 | 23 km/h | 3.4 mm | 79,00 | 82,00 | 1023 | 462 |
| 3.01.2020 | 1 | 11 km/h | 0.0 mm | 81,00 | 39,00 | 1022 | 1793 |
| 4.01.2020 | 2 | 6 km/h | 0.0 mm | 7,00 | 22,00 | 1018 | 3481 |
| 5.01.2020 | 3 | 4 km/h | 0.0 mm | 57,00 | 61,00 | 1015 | 6284 |
| 6.01.2020 | 2 | 14 km/h | 18.4 mm | 93,00 | 97,00 | 1008 | 1900 |
| 7.01.2020 | 4 | 7 km/h | 10.0 mm | 95,00 | 97,00 | 1009 | 3403 |
| 8.01.2020 | 1 | 17 km/h | 6.8 mm | 94,00 | 87,00 | 1016 | 107 |
| 9.01.2020 | -2 | 13 km/h | 2.2 mm | 85,00 | 71,00 | 1024 | 2868 |
| 10.01.2020 | -1 | 4 km/h | 0.0 mm | 76,00 | 6,00 | 1026 | 11166 |
| 11.01.2020 | 3 | 5 km/h | 0.0 mm | 66,00 | 3,00 | 1024 | 11551 |
| 12.01.2020 | 1 | 6 km/h | 2.2 mm | 81,00 | 85,00 | 1024 | 6375 |
| 13.01.2020 | 1 | 5 km/h | 0.0 mm | 94,00 | 64,00 | 1027 | 10272 |
| 14.01.2020 | 3 | 5 km/h | 0.0 mm | 86,00 | 44,00 | 1026 | 10758 |
| 15.01.2020 | 3 | 4 km/h | 0.0 mm | 86,00 | 48,00 | 1025 | 2843 |
| 16.01.2020 | 3 | 6 km/h | 0.5 mm | 83,00 | 60,00 | 1022 | 1773 |
| 17.01.2020 | -1 | 4 km/h | 0.0 mm | 85,00 | 33,00 | 1022 | 2172 |
| 18.01.2020 | -2 | 5 km/h | 0.0 mm | 91,00 | 37,00 | 1022 | 2689 |
| 19.01.2020 | -2 | 3 km/h | 0.0 mm | 88,00 | 33,00 | 1022 | 4279 |
| 20.01.2020 | -2 | 9 km/h | 0.1 mm | 87,00 | 51,00 | 1031 | 3188 |
| 21.01.2020 | -3 | 11 km/h | 0.2 mm | 89,00 | 75,00 | 1036 | 5270 |
| 22.01.2020 | -2 | 3 km/h | 0.0 mm | 84,00 | 17,00 | 1031 | 12090 |
| 23.01.2020 | 0 | 9 km/h | 0.6 mm | 74,00 | 29,00 | 1025 | 6977 |
| 24.01.2020 | -3 | 6 km/h | 0.2 mm | 82,00 | 29,00 | 1033 | 10566 |
| 25.01.2020 | 2 | 4 km/h | 0.0 mm | 65,00 | 1,00 | 1030 | 12420 |
| 26.01.2020 | 4 | 3 km/h | 0.0 mm | 61,00 | 33,00 | 1027 | 10187 |
| 27.01.2020 | 6 | 5 km/h | 0.0 mm | 66,00 | 37,00 | 1023 | 609 |
| 28.01.2020 | 4 | 9 km/h | 0.9 mm | 87,00 | 72,00 | 1017 | 3939 |
| 29.01.2020 | 6 | 11 km/h | 0.0 mm | 82,00 | 31,00 | 1016 | 8820 |
| 30.01.2020 | 6 | 15 km/h | 6.4 mm | 89,00 | 72,00 | 1015 | 1139 |
| 31.01.2020 | -1 | 7 km/h | 3.2 mm | 83,00 | 34,00 | 1021 | 11446 |

## *C. Prediction Model Structure*

Solar power plant generation data and meteorological data were collected on a daily basis over a period of 6 months; in other words, the dataset consists of a total of 180 measurements. This data was divided into two parts: one for the training phase and the other for the testing phase. Data from the first 5 months was used for training, while data from the final month was used to test the performance of the prediction system. Prediction performance was evaluated against actual datasets using one month of solar power plant generation data. During the artificial neural network (ANN) training phase, the 5 months of data were divided into three groups—training (90%), validation (5%), and testing (5%)—with the data selection performed randomly. Data from five months were used to train the artificial neural networks. Data from the sixth month were set aside to evaluate the predictive performance of the trained networks.

The proposed artificial neural network forecasting model takes six different meteorological parameters as inputs: temperature, wind speed, precipitation, humidity, cloud cover, and pressure. The neural network model processes these data to estimate the amount of electrical generation as the target output. The symbols used in the preceding equation correspond to these input parameters:

- Ti: Temperature
- Wi: Wind Speed
- Ri: Precipitation (Rain)
- Hi: Humidity

- Ci: Cloud Cover
- Pi: Pressure

Through this architecture, the impact of changes in environmental conditions on electrical generation is modeled using an artificial neural network.

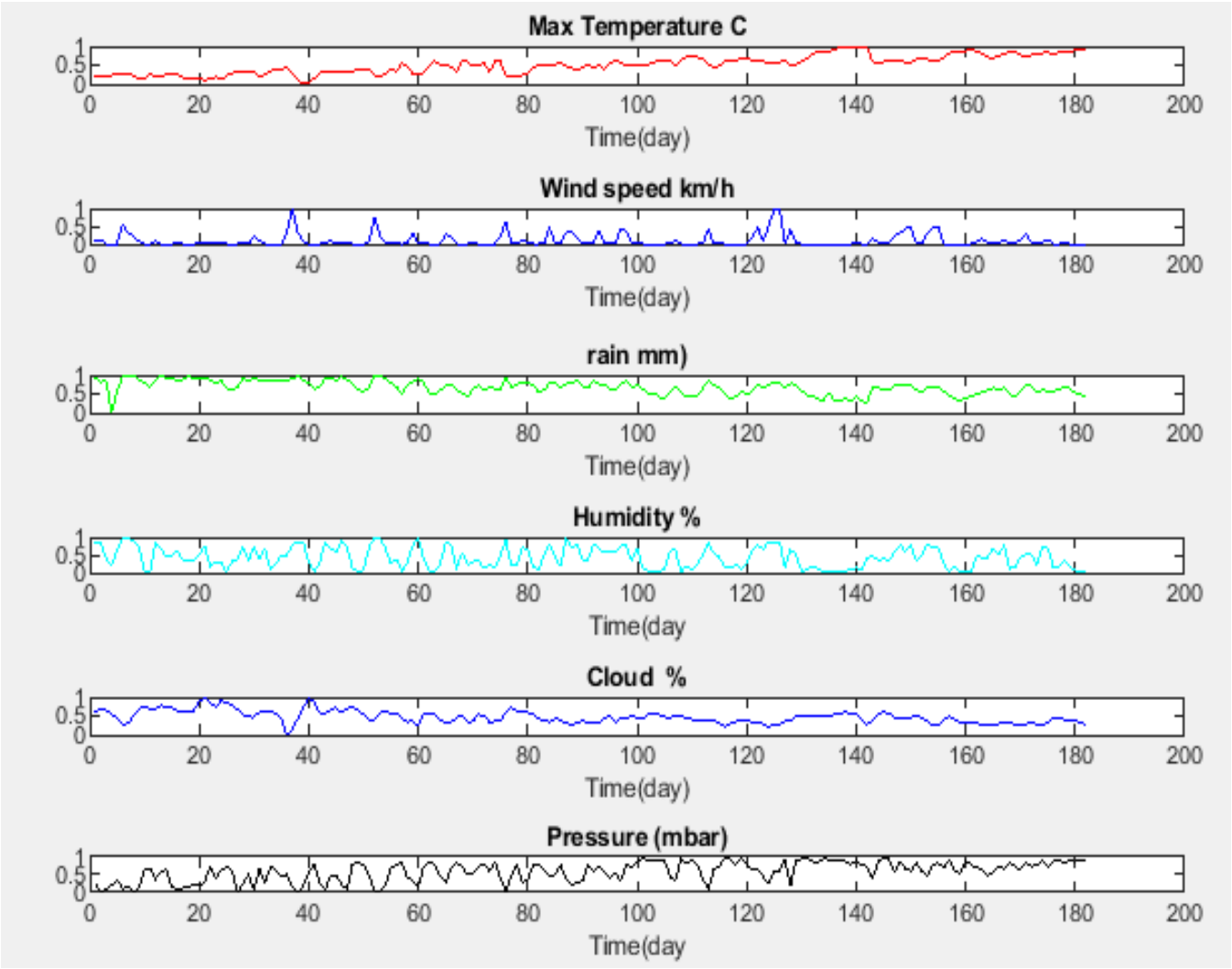

**Figure 5.** Normalized input paramters for neural networks

### *D. Structure of an Artificial Neural Network*

This model employs an artificial neural network architecture with 12 hidden layers to estimate solar energy production based on meteorological data. The dataset is structured with a split of 90% for training, 5% for validation, and 5% for testing, using the Mean Squared Error (MSE) function as the performance metric. By processing environmental input measurements—such as pressure, temperature, and humidity—the model calculates an estimate for the k-th solar energy production value (fk). Our neural network approximates a function defined as follows:

$$fk = f\ (\text{Ti, W}i\text{ ,T}i\text{, H}i\text{, Ri, Ci }) \tag{2}$$

Here, $fk$ is the k-th predicted solar generation, $pi$ is the i-th pressure measurement, $ti$ is the i-th temperature measurement, and $hi$ is the i-th humidity measurement.

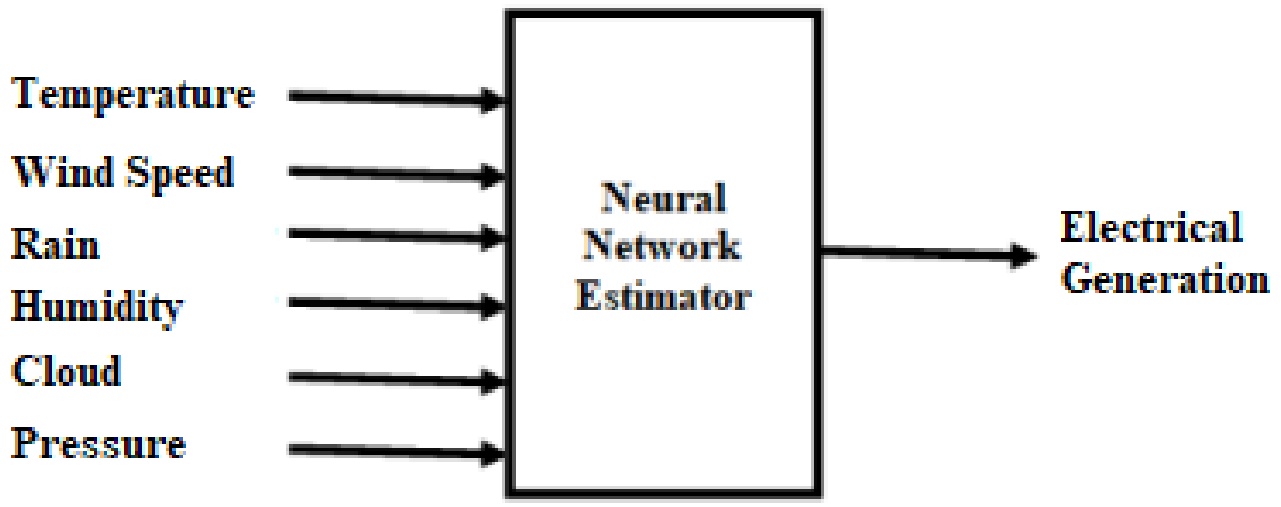

**Figure 6.** Recommended input-output parameters for neural networks

Input Layer: This is the first layer where raw data from the outside world or a dataset is fed into the model. Each neuron in this layer represents an input parameter (for example, variables such as Temperature, Wind Speed, Humidity, or Pressure, as seen in the previous visualization). No calculations are performed in this layer; the data is simply passed on to the next layer.

Hidden Layers: These are the intermediate layers located between the input and output layers, which can be considered the "brain" of the model. These layers learn complex patterns, relationships, and features within the inputs. A network may contain multiple hidden layers (as is the case with Deep Learning models). For instance, the "hidden layer size of 12" mentioned in the previous model refers to the capacity of neurons or the structural configuration within this intermediate layer.

Output Layer: This is the final layer that transforms the processed information received from the hidden layers into a definitive result. It provides the model's prediction or classification outcome to the outside world (for example, the amount of electrical energy to be generated by solar panels).

The proposed artificial neural network (ANN), which utilizes local meteorological measurements, is trained using three different learning algorithms. This study investigates the optimal learning method based on the performance of each algorithm. By leveraging these three distinct learning approaches, a hybrid learning-based estimation method has been developed to predict solar energy generation from environmental meteorological parameters.

1. **Levenberg-Marquardt (LM) Method:** The Levenberg-Marquardt method is essentially a least-squares computation technique based on the principle of maximum neighborhood. This method is generally not affected by the problem of slow convergence. The LM algorithm is designed to approximate a second-order training rate without the need to compute the symmetric Hessian matrix, which involves second-order partial derivatives of the function $f(x)$.

**2. Bayesian Regularization (BR) Method**: Bayesian regularization is based on the updating of weight and bias values. It minimizes a combination of squared errors and weights, seeking to determine the optimal configuration for the network. Regularization techniques compel the network to maintain lower weight values, which results in a smoother network response and reduces the likelihood of overfitting.

**3. Scaled Conjugate Gradient (SCG) Method:** The SCG algorithm is a variant of the conjugate gradient method that employs a scaled step size. Weights are adjusted along conjugate directions; however, to avoid time-consuming line searches at each iteration, it integrates a model-trust-region approach with the conjugate gradient method to scale the step size. However, this method generally involves less computational complexity and requires less memory for each iteration. To train a neural network using SGD, the weights, inputs, and activation functions must have derivative functions.

### *E. Performance Indicators Used*

RMSE (Root Mean Square Error) is a statistical metric that measures how close a forecasting system’s predictions are to the actual values. It calculates the magnitude of the error—that is, how far the system’s predictions deviate from the actual values. The RMSE value is the square root of the mean of the squared errors. This metric is used to evaluate the performance and accuracy of a forecasting system; a lower value indicates a better-performing system. An RMSE value between 0.01 and 0.1 signifies high performance, as it indicates that the predictions are very close to the actual values, reflecting both high accuracy and reliability.

MAPE (Mean Absolute Percentage Error) is a statistical metric used to assess the accuracy of a forecasting system. It is calculated by determining the percentage deviation of the predicted values from the actual values. In other words, MAPE indicates the extent to which the predictions align with the actual data, expressed as a percentage. Lower MAPE values point to a more accurate forecasting system, while higher values suggest a lower level of accuracy. A MAPE value between 0 and 6 indicates that the forecasting algorithm is performing very successfully, demonstrating that the predictions are close to the actual data and that the algorithm possesses a high degree of accuracy.

$R^2$ is a statistical metric—also known as the coefficient of determination—that measures the proportion of the variance in the observed data that is explained by the forecasting model. Its values range from 0 to 1; a higher value indicates a greater capacity for the model to successfully explain the data. For example, if the $R^2$ value is 0.70, the prediction model explains 70% of the observed data, while failing to account for the remaining 30%. As the $R^2$ value approaches 1, the model's ability to explain the data increases, allowing for more accurate predictions.

Regression plots, used to evaluate the performance of a prediction model, illustrate the relationship between the model's predicted values (output) and the actual values (target). The correlation coefficient (R) provides a numerical measure of the strength of this relationship. Values close to 1 indicate that the model's predictions are closer to the actual values, signifying better performance.

## IV. RESULTS OBTAINED

Examining the relationship between the model's predicted values (Output) and the actual values (Target) via regression curves, the correlation coefficient (R) provides a numerical representation of the strength of the input-output relationship. Values close to 1 indicate that the model's predictions are very close to the actual values, signifying better performance

### *A. Scaled Conjugate Gradient (SCG) Method Results:*

For the SCG method, the results are as follows in Figure 7:
The R-value for the training data is 0.81254, suggesting that the model has achieved a good fit on the training data. The R-value for the validation data is 0.89677. It is evident that the model performs very well on data it has not encountered during training, which demonstrates a strong generalization capability. The R-value for the test data is 0.71779. While the performance on the test data is lower than that on the training and validation sets, it remains at an acceptable level. The R-value for the entire dataset is 0.81612, indicating that the model performs well across the complete dataset.

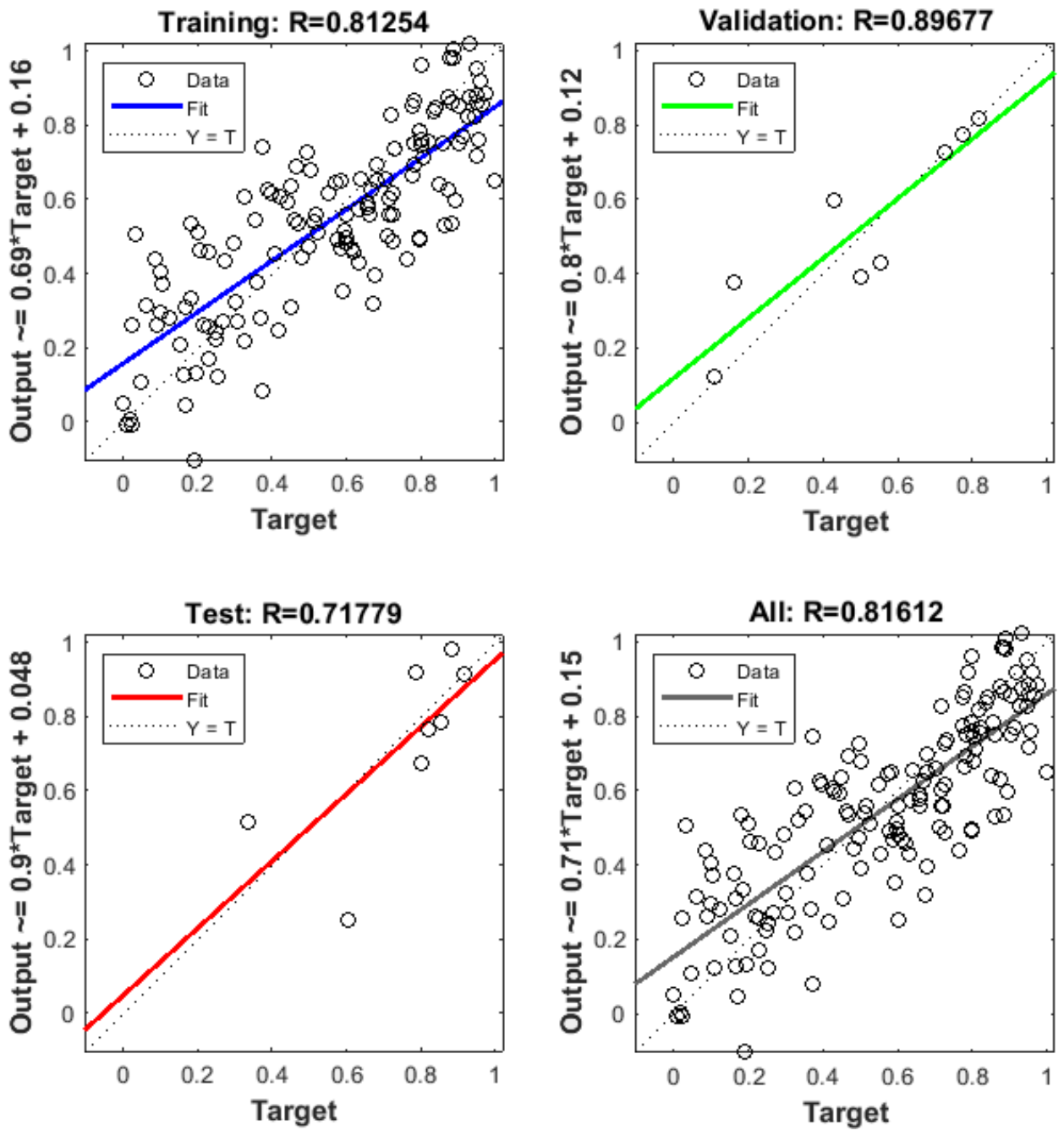

**Figure 7.** For the SCG method The R-value results

Figure 8 illustrates the error rate of the SCG model at each training iteration (epoch), with the best performance occurring at the point where the error is lowest. The plot shows that the best performance was achieved at the 14th epoch, where the Mean Squared Error (MSE) value is 0.012706. Overfitting: After approximately the 4th epoch, while the training and validation errors continue to decrease, the test error rises sharply. This indicates that the model has begun to memorize the training data.

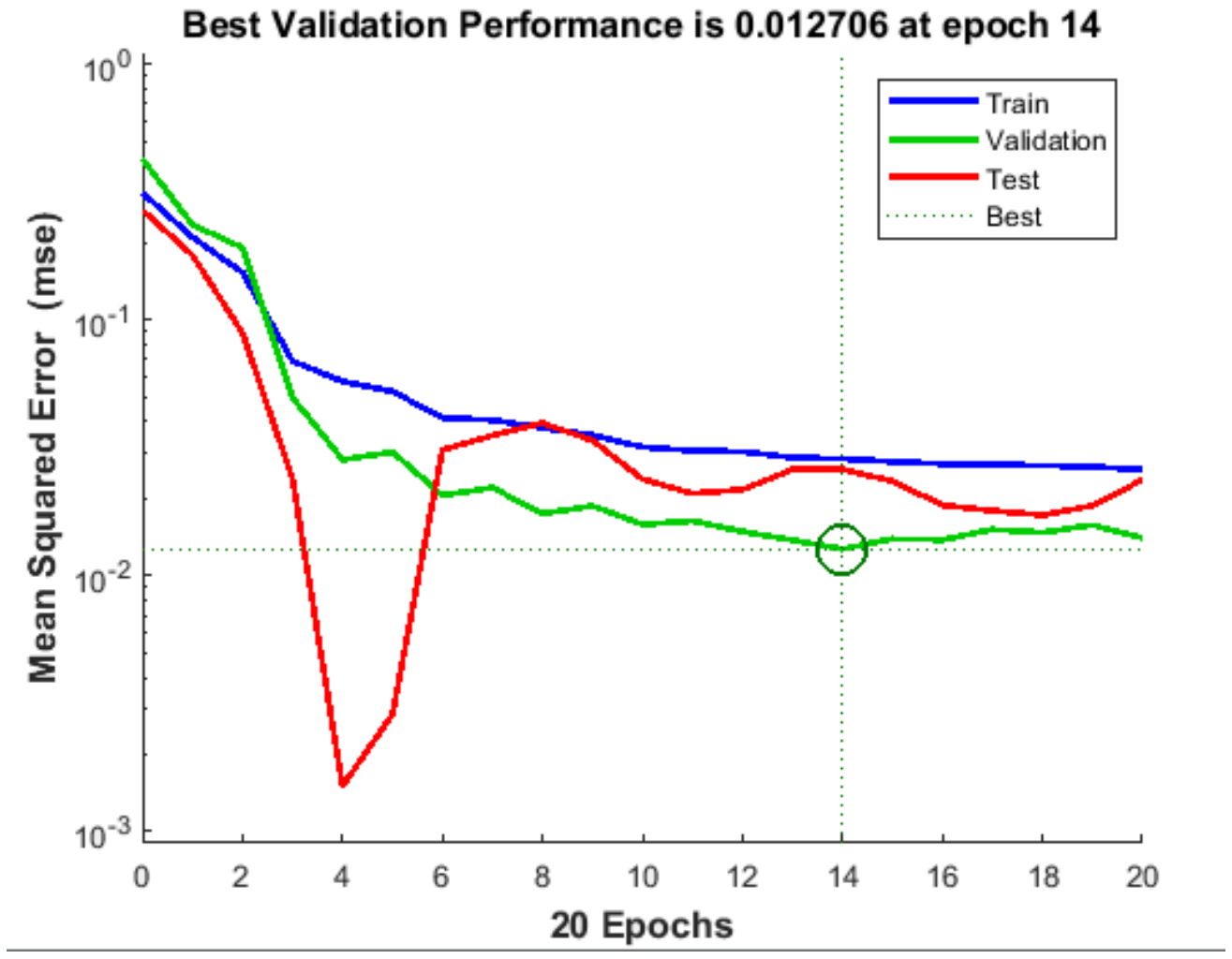

**Figure 8.** Performance Plot (Mean Squared Error - MSE) for the SCG method

Figure 9 compares the values predicted by the SCG model (Forecast) with the actual observed values (Observed). Although the model's predictions (blue bars) and the actual values (red line) generally appear to align, there are notable deviations at certain points. For instance, on days 6 and 12, the predictions are higher than the observed values.

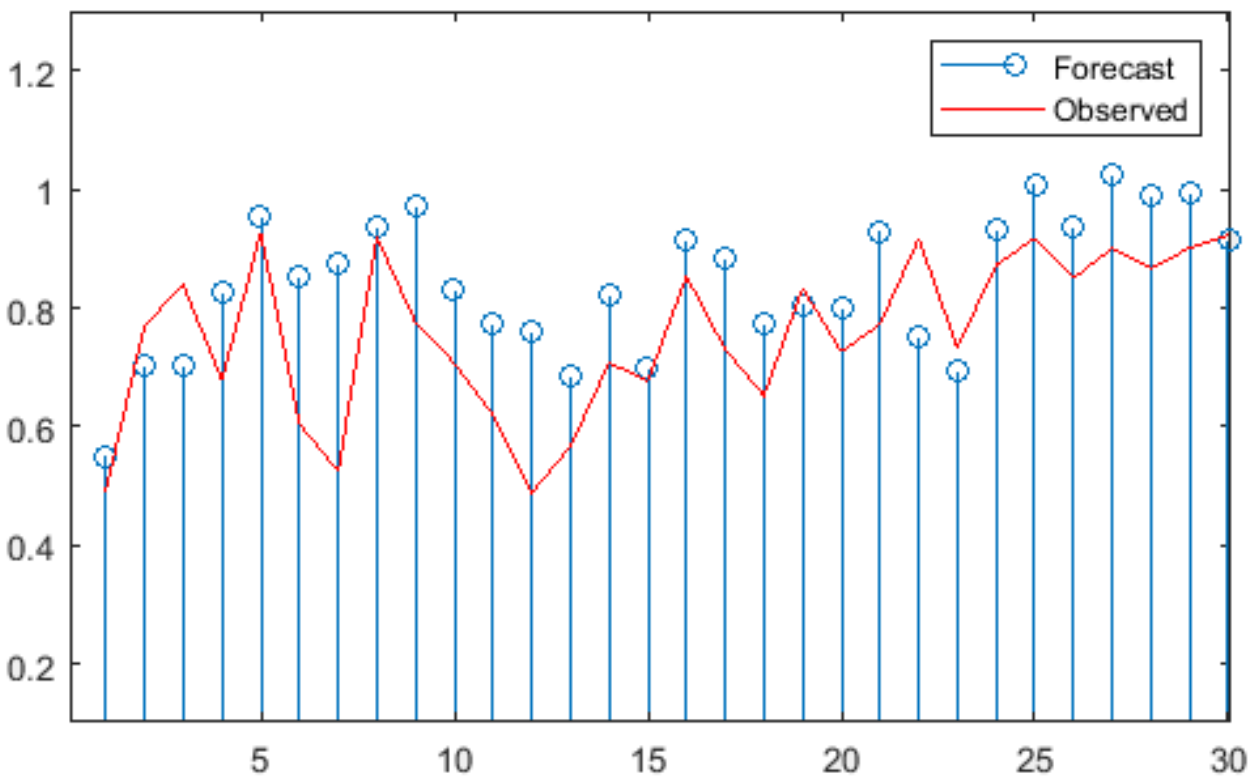

**Figure 9.** Comparison of Predicted and Observed Values for the SCG Method

Figure 10 illustrates the daily prediction errors of the SCG model. RMSE (Root Mean Square Error) represents the square root of the mean of the squared errors and indicates the average magnitude of the error. According to the graph, the error peaks on the 6th and 12th days, with values approaching 0.1. MAPE (Mean Absolute Percentage Error) expresses the error rate as a percentage. Based on the graph, the highest error rate occurs on the 6th day (approximately 6%), followed by the 12th day (approximately 5%).

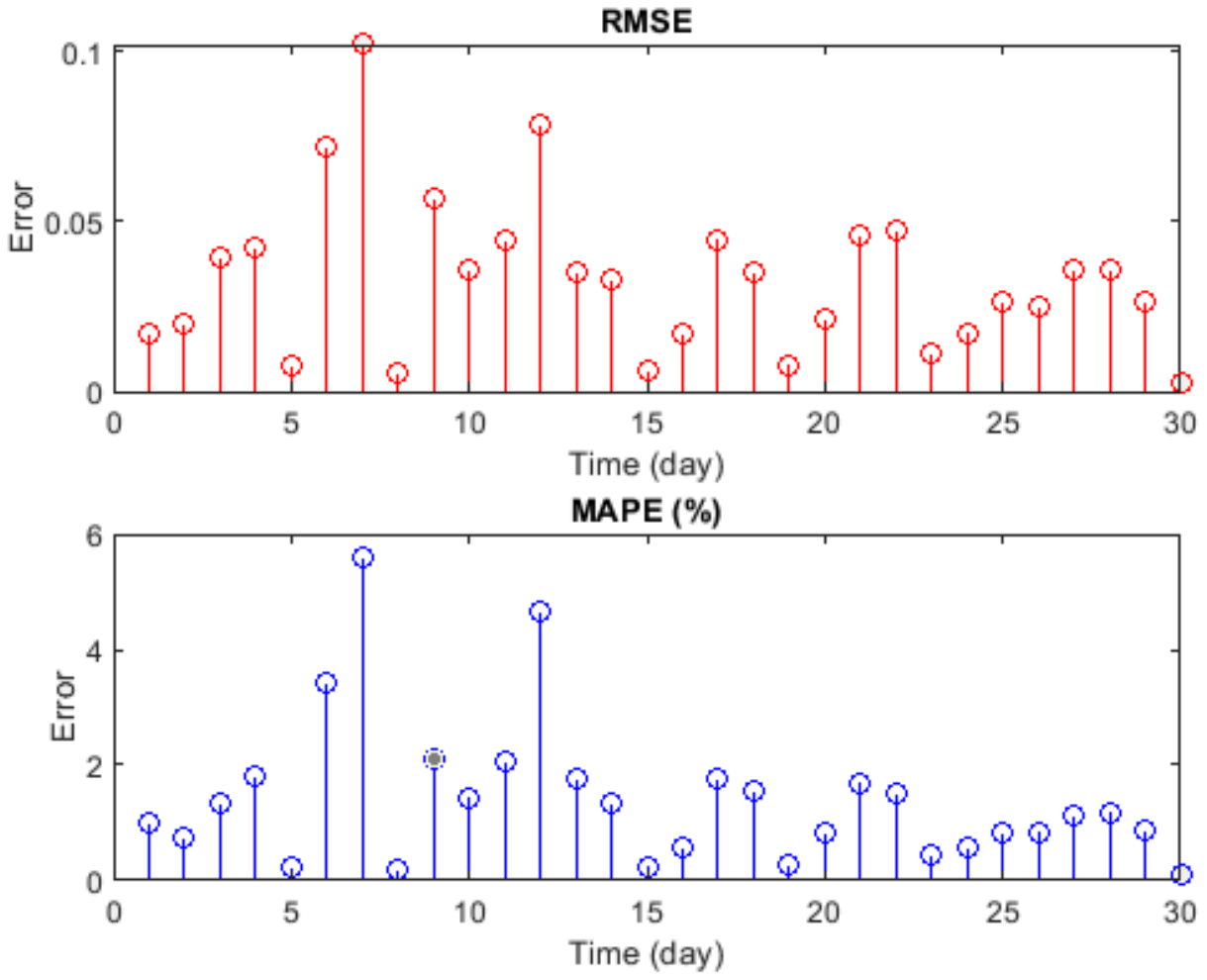

**Figure 10.** Error Plots (RMSE and MAPE) of SCG model

Overall, while the SCG model demonstrates a strong generalization capability on the validation data (R=0.89677), there are significant prediction errors, particularly on days 6 and 12. This suggests that the model struggles to predict these specific data points.

## *B. Bayesian Regulation (BR) Method Results:*

For the BR method, the regression results are as follows in Figure 11. For the training data, the R-value is 0.82486, indicating a very good fit on the training set. For the test data, the R-value is 0.8126. The model demonstrates high performance on test data that it had not encountered during training, which suggests a strong generalization capability. For the entire dataset, the R-value is 0.82548, showing that the model performs well across the complete dataset.

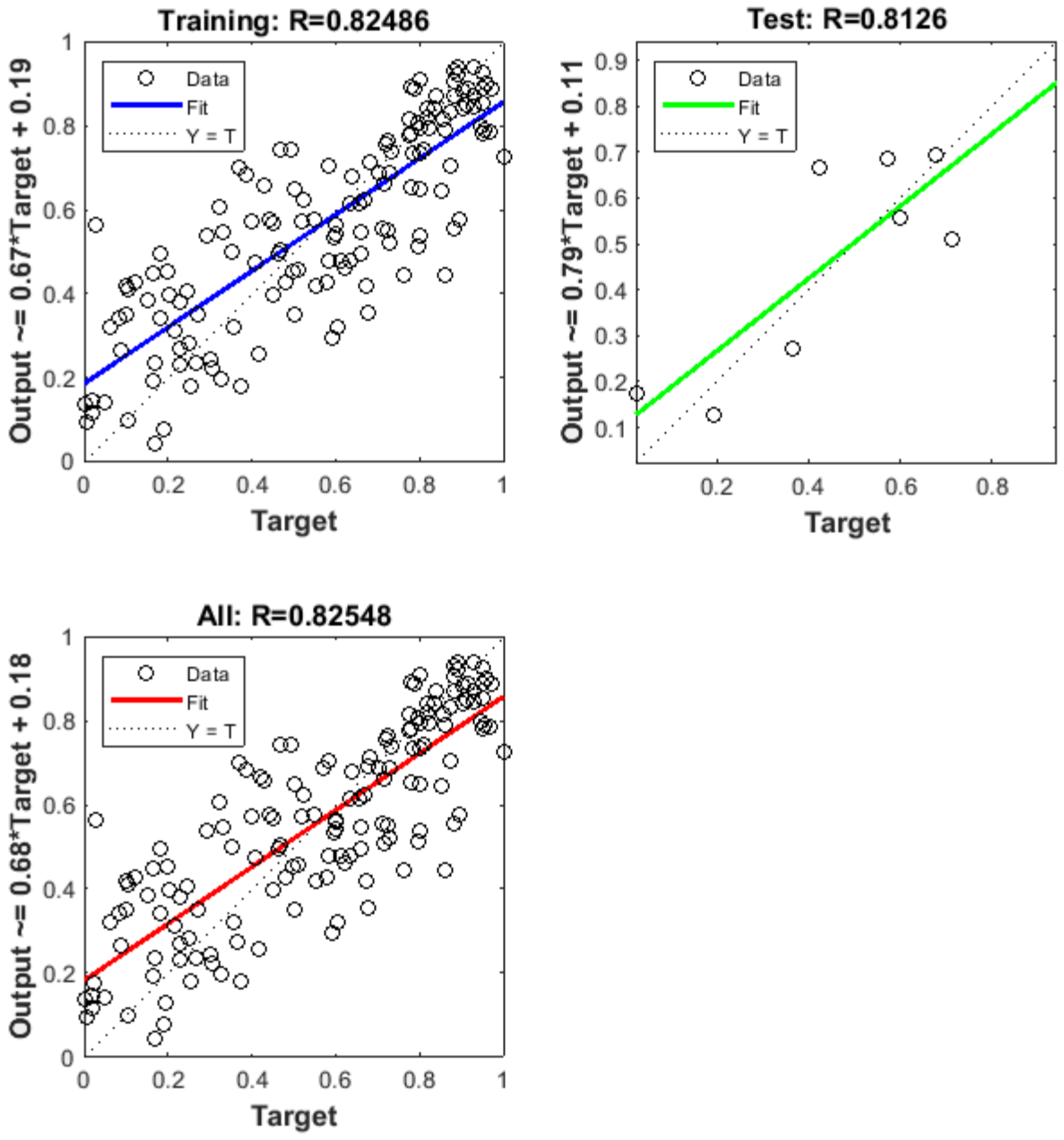

**Figure 11.** For the BR method The R-value results

Figure 12 illustrates the model's error rate at each training iteration (epoch). The best performance occurs at the point where the error is at its lowest. The plot indicates that the best performance was achieved at epoch 48, with a Mean Squared Error (MSE) value of 0.026472. It can be observed that the model's error rate stabilizes after approximately 20 epochs; this suggests that the model completed its learning process around that point, and further epochs did not yield any significant improvement in performance.

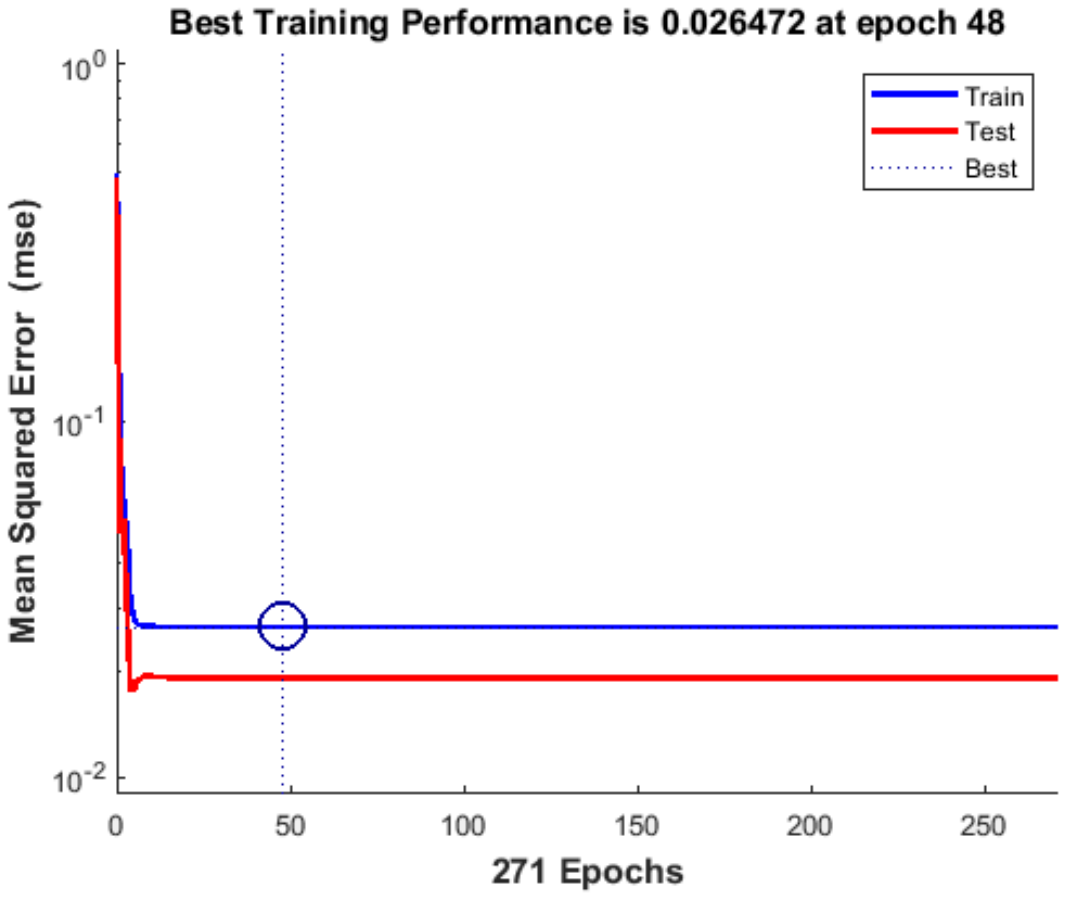

**Figure 12.** Error Performance (MSE) for the BR method

In Figure 13 compares the values predicted by the model (Forecast) with the values actually observed (Observed). While the model's predictions (blue bars) and the actual values (red line) generally appear to align, there are noticeable deviations at certain points. For instance, it is noteworthy that there are significant discrepancies between the predicted and observed values on days 6, 9, 15, and 22.

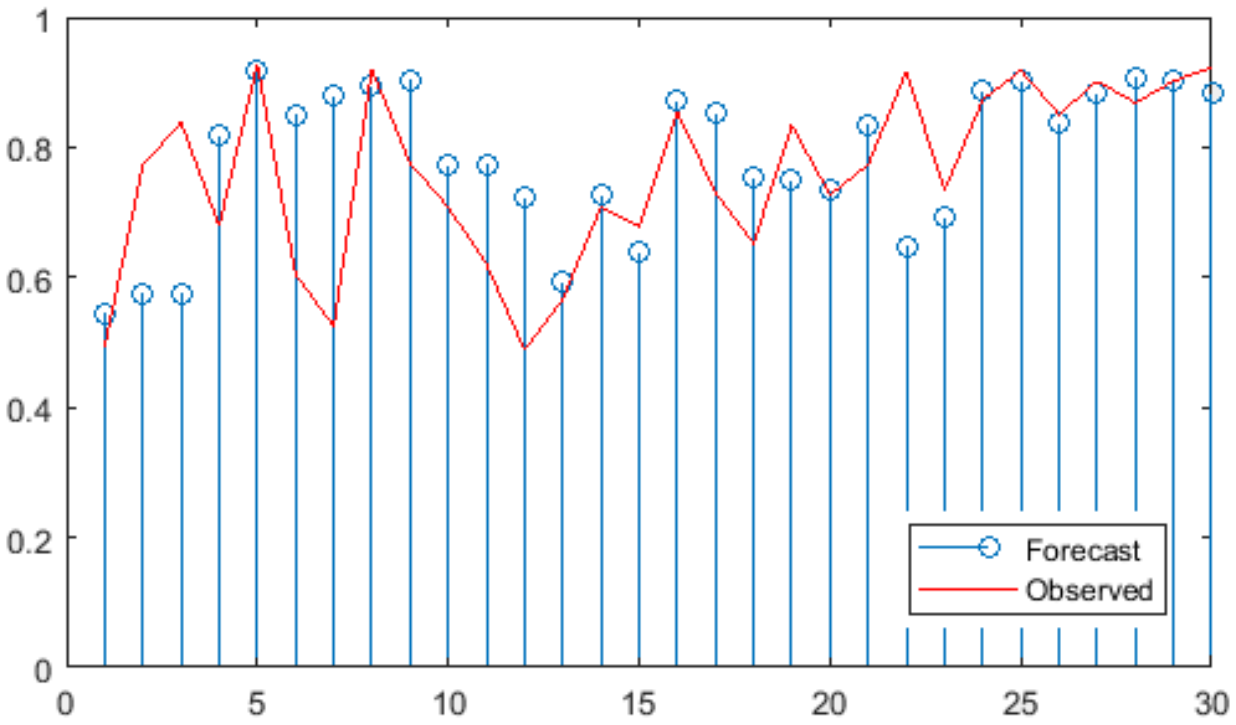

**Figure 13.** Comparison of Predicted and Observed Values for the BR Method

Figure 14 display prediction errors on a daily basis. RMSE represents the average magnitude of the error. In the plot, day 6 stands out with the highest error (close to 0.1). Other instances of high error are observed on days 4, 8, 12, and 22. MAPE is expresses the error rate as a percentage. The plot shows that the highest error rate occurs on day 6 (nearly 6%), followed by days 8 and 12.

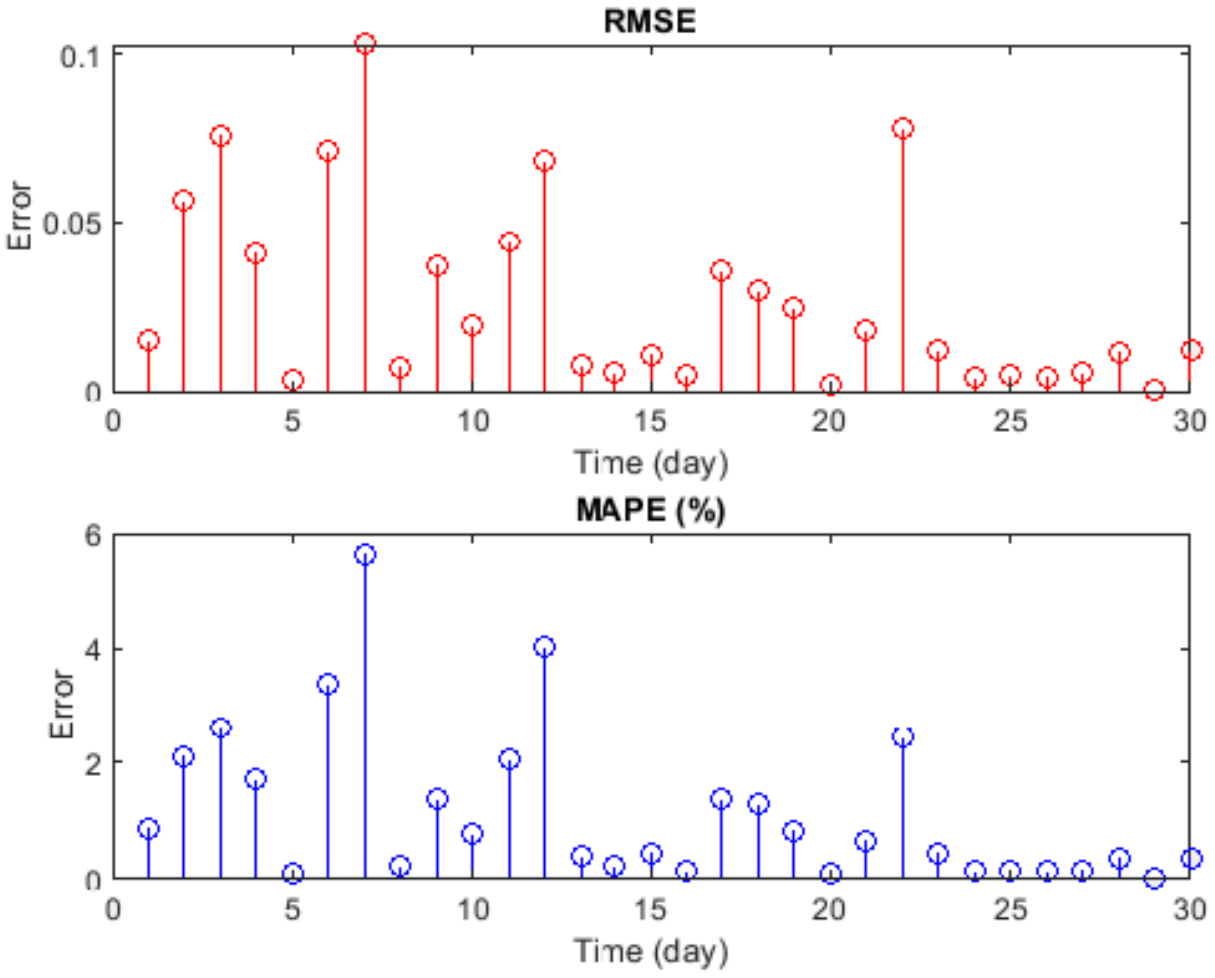

**Figure 14.** Error Plots (RMSE and MAPE) of BR model

Overall, while the BR model's performance metrics—particularly the R-values—indicate a good capacity for generalization, there are high prediction errors on certain specific days (notably days 6 and 22). This suggests that the model struggles to predict these particular data points.

### *C. Levenberg-Marquardt (LM) Yöntemi Sonuçları*

Based on the results obtained from the LM model is shown in Figure 15. For the Training Data the R value is 0.85724, indicating that the model achieved a good fit on the training data. For the Validation Data the R value is 0.88147. This suggests that the model performs well on data it has not encountered during training, demonstrating good generalization capability. For the Test Data the R value is 0.6701. Performance on the test data is lower than that on the training and validation sets; this may imply that the model has not fully adapted to new data, or that the structure of the test dataset differs from the others. For All Data the R value is 0.85352, showing that the model performs well across the entire dataset.

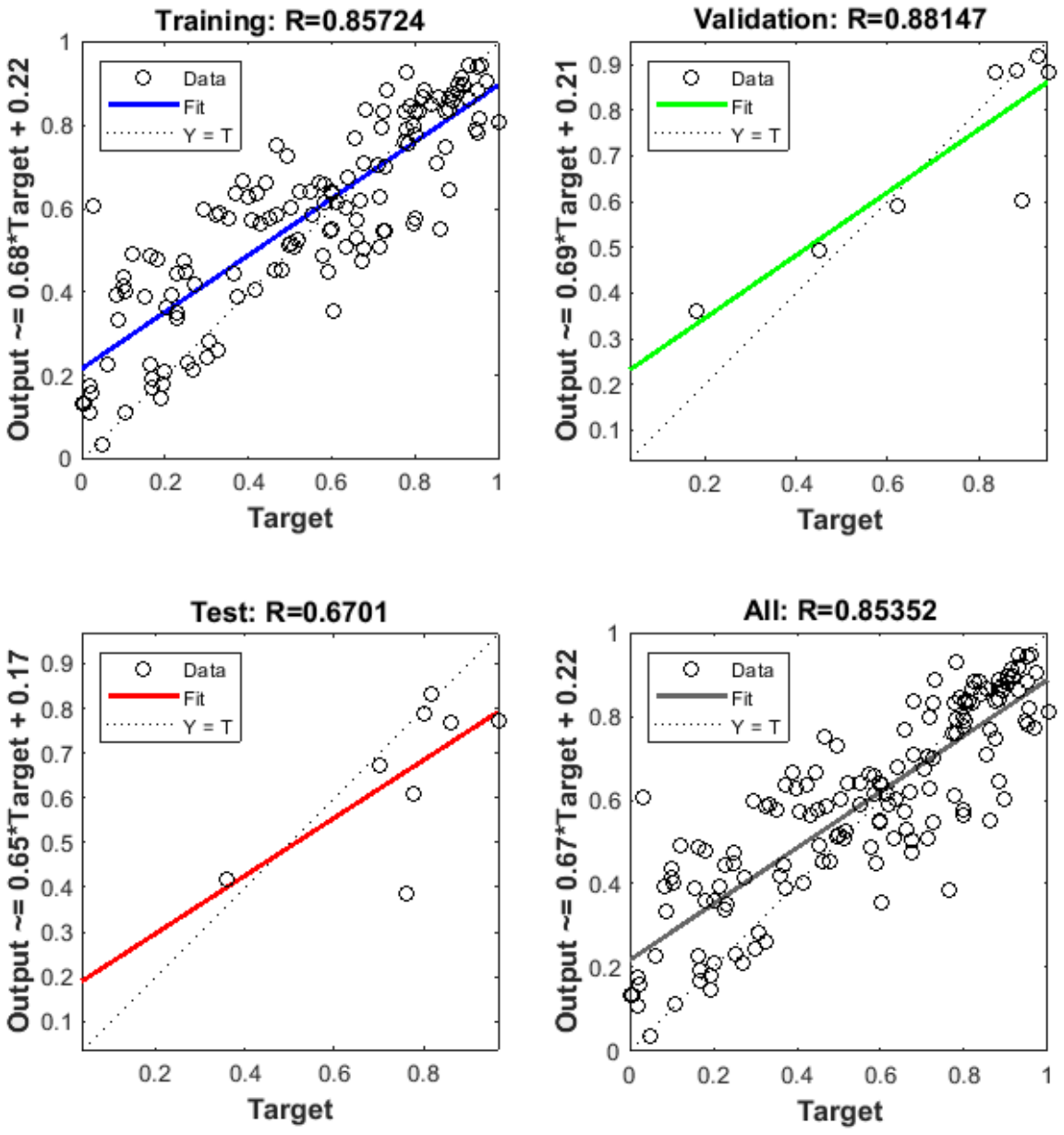

**Figure 15.** For the LM method The R-value results

Figure 16 displays the LM model's error rate at each training iteration (epoch). The best performance occurs at the point where the error is at its lowest. For validation performance, the plot indicates that the best performance was achieved at epoch 4, with a MSE value of 0.015981. Overfitting, beyond epoch 4, the validation (green) and test (red) errors begin to rise, while the training error (blue) continues to decrease. This indicates that the model has begun to memorize the training data and is losing its ability to generalize to new data. The most appropriate course of action would be to stop the model after the 4th iteration.

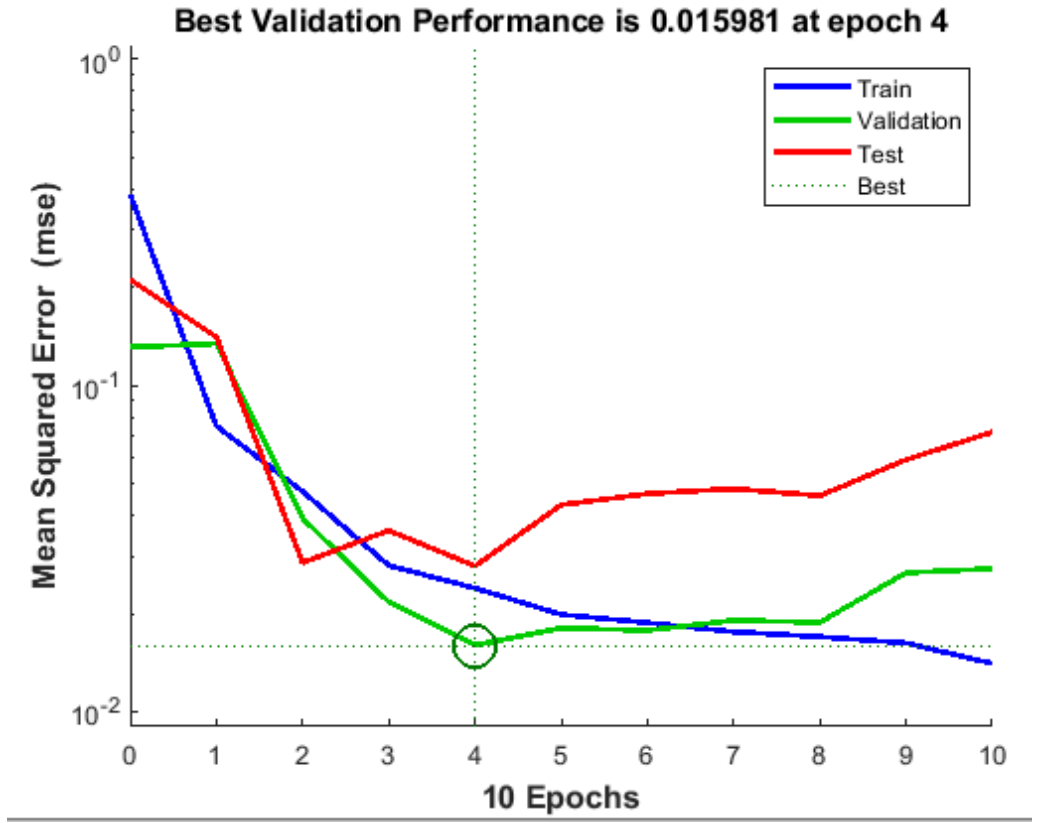

**Figure 16.** Error Performance (MSE) for the LM method

Figure 17 compares the values predicted by the LM model (Forecast) with the actual observed values (Observed). While the model's predictions (blue bars) are generally close to the observed values (red line), there are noticeable deviations at certain points. For instance, the predictions are higher than the observed values on days 6 and 9, and lower on day 21.

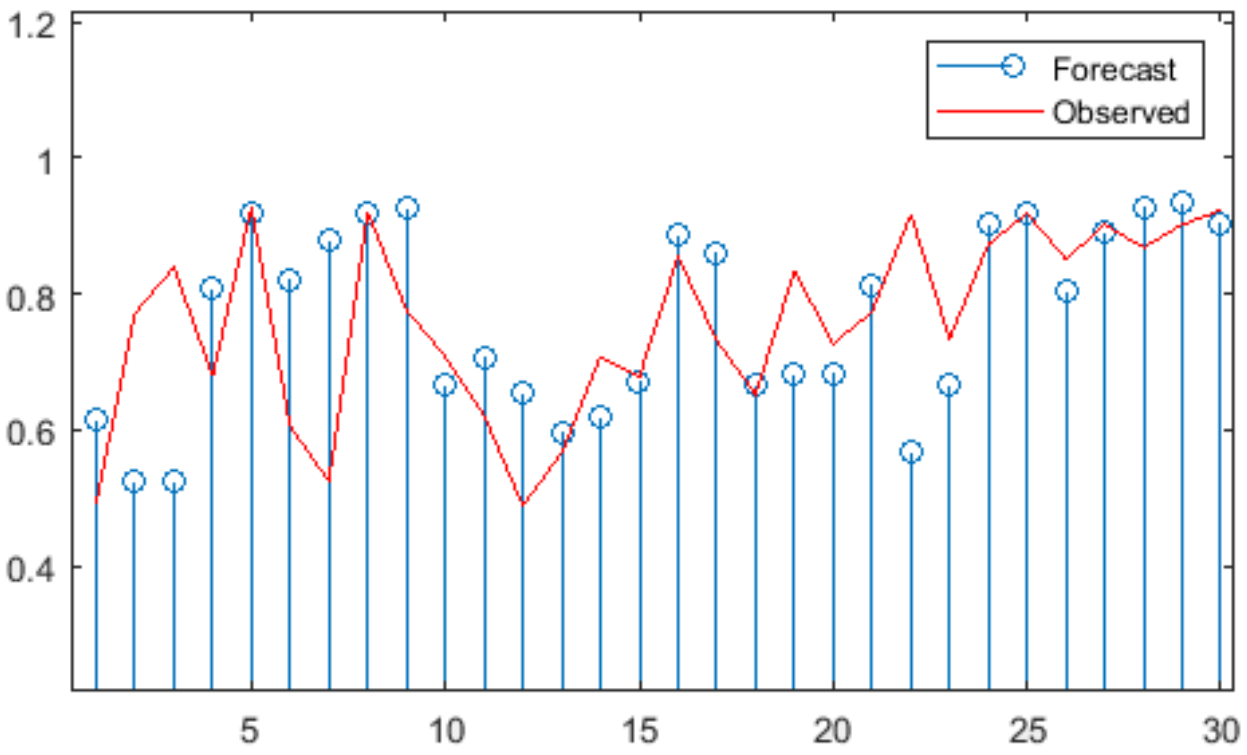

**Figure 17.** Comparison of Predicted and Observed Values for the LM Method

Figure 18 provide a more detailed look at the prediction errors. RMSE represents the square root of the error, indicating the average magnitude of the error. The curve shows that the error reaches its peak on days 6 and 22, with values close to 0.1. MAPE expresses the error rate as a percentage. Day 6 stands out on the chart with the highest error rate (nearly 6%).

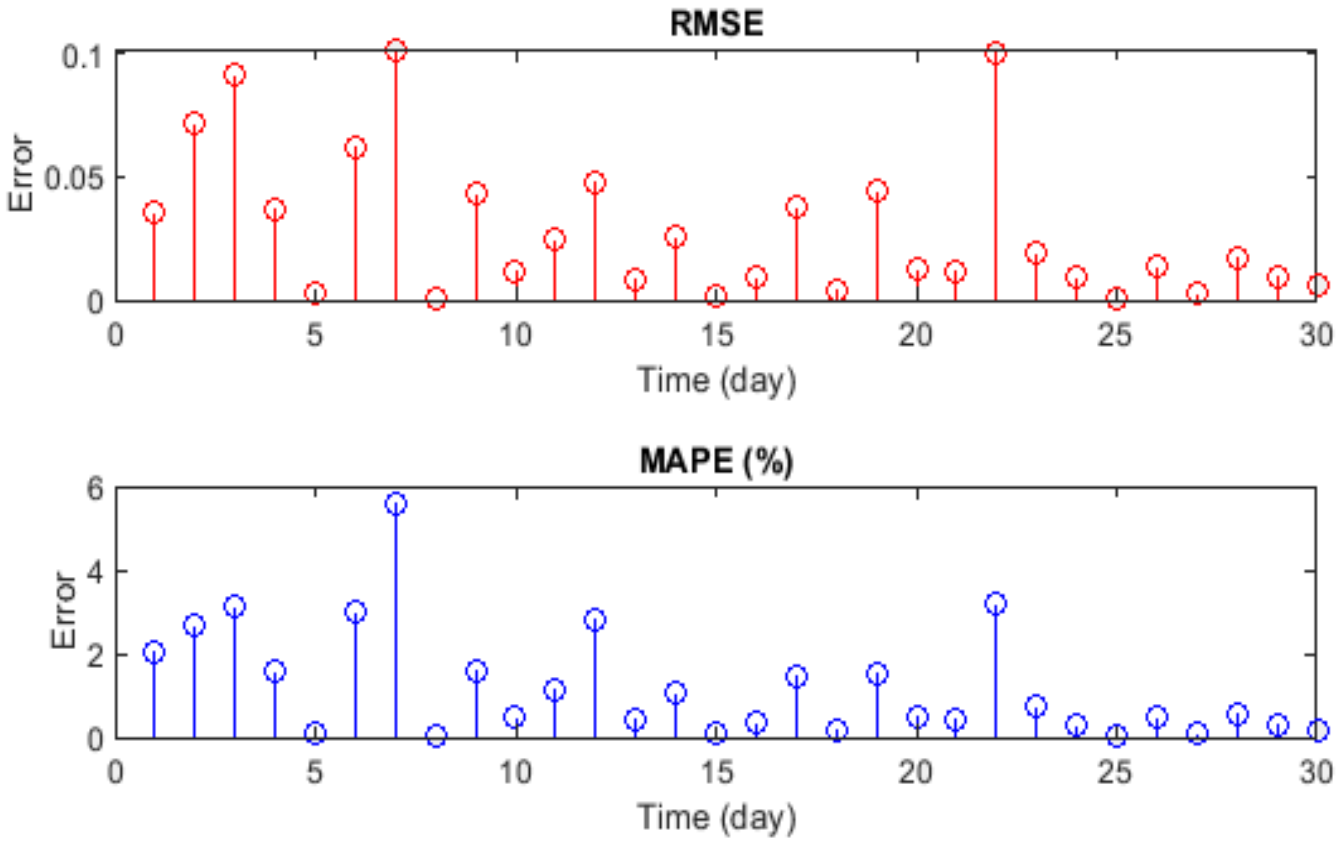

**Figure 18.** Error Plots (RMSE and MAPE) of LM model

Overall, while the LM model demonstrates good generalization capability (Validation R = 0.88147), its performance on the test data is somewhat lower (R = 0.6701). Prediction errors (RMSE and MAPE) are notably higher on days 6 and 22, suggesting that the model struggles to predict specific data points.

## V. KEY FINDINGS: GENERAL PERFORMANCE COMPARISON OF METHODS

By evaluating the graphs that compare the performance of three different models, the strengths and weaknesses of each method have been presented.

TABLE 2
REGRESSION ANALYSIS (R VALUES)

| Method | Training R | Validation R | Test R | All Data R |
| --- | --- | --- | --- | --- |
| SCG | 0.81254 | 0.89677 | 0.71779 | 0.81612 |
| BR | 0.82486 | - | 0.8126 | 0.82548 |
| LM | 0.85724 | 0.88147 | 0.6701 | 0.85352 |

As shown in Table 2, in terms of Best Overall Performance, LM achieves the highest R-values on both the training set and the entire dataset, indicating that the model provides the best overall fit to the data. Regarding Best Generalization Capability, SCG yields the highest R-value on the validation data (0.89677), demonstrating the model's superior ability to generalize to new data not encountered during training. As no validation data was provided for Method 2, a direct comparison is not feasible. Based on Test Data Performance, BR attains the highest R-value on the test set (0.8126), which suggests that the model’s performance on entirely new, independent data is the most consistent.

TABLE 3
PERFORMANCE CURVE (MSE VALUES)

| Method | Best MSE | Cycle to Reach Best MSE (Epoch) |
| --- | --- | --- |
| SCG | 0.012706 | 14 |
| BR | 0.026472 | 48 |
| LM | 0.015981 | 04 |

Looking at the Performance Curve values provided in Table 3, SCG achieves the lowest MSE, indicating that it operates with the least amount of error. However, the sudden spike in the test data (as seen in the graph) may be a sign of overfitting. In terms of the earliest convergence, LM reaches its best performance in the shortest time (at the 4th iteration). This suggests that the model learns rapidly and requires fewer computational resources.

TABLE 4
PREDICTION AND ERROR PLOTS

| Method | Days with High MSE and MAPE | Commentary |
| --- | --- | --- |
| SCG | Days 6 and 12 | Predictions deviate significantly from actual values on these specific days. Errors spike sharply |
| BR | Days 6 and 22 | Similarly, day 6 shows the highest error. Day 22 also exhibits a high error |
| LM | Days 6 and 22 | Days 6 and 22 yield the highest RMSE and MAPE values. The model struggled the most on these days |

As shown in Table 4, a common weakness is that all three methods exhibit high error values on day 6, while two of the methods show similar high error values on day 22. This indicates that the characteristics of the dataset on these specific days differ from those on other days, and that the models struggle to capture these variations.

Evaluating the results of the models; SCG exhibits the best generalization capability (Validation R: 0.89677) and the lowest error (MSE: 0.012706). However, its poor performance on the test data—combined with a rapid increase in test error after the 4th iteration—indicates a risk of overfitting. Among the three methods, BR demonstrates the most consistent performance on the test data (R: 0.8126), suggesting that it is the most reliable model when presented with new, unseen data. LM is the fastest-learning method (achieving its best performance by the 4th iteration) and yields the highest overall R-value (R: 0.85352 across all data). Nevertheless, its performance on the test data is lower compared to the other methods.

When comparing the models in terms of performance; Regarding overall success (All R)—analyzing all datasets collectively—the LM algorithm exhibits the highest correlation coefficient ($R = 0.85352$), followed by BR ($R = 0.82548$) and SCG ($R = 0.81612$). In terms of training and model fit, the LM algorithm achieves the highest success during the training phase ($R = 0.85724$), while the SCG algorithm attains the highest score during the validation phase ($R = 0.89677$). Regarding generalization capability (testing), the BR algorithm ($R = 0.8126$) demonstrates a more balanced and stable generalization performance on unseen data compared to the other models. The correlation values for LM and SCG during the testing phase are slightly lower.

## VI. CONCLUSION

The proposed artificial neural network (ANN), which incorporates local meteorological measurements, was trained using three different learning algorithms. This study investigates the optimal learning method by evaluating the performance of each algorithm. Considering various weather conditions is essential for the efficiency of solar panels and for achieving more effective energy production. Meteorological data—such as sunshine duration, temperature, pressure, and humidity—from the vicinity of a solar power plant can be utilized to forecast its energy output. Generating such forecasts for solar power plants is of great importance. In this study, production forecasting was performed for a solar power plant—a facility based on a renewable energy source. The analysis is grounded in six months of production data (from January 2020 to June 2020) from a solar power plant located in western Türkiye, alongside corresponding meteorological data. Given the success of artificial intelligence applications—encompassing both linear and non-linear models—in predictive tasks, three feed-forward backpropagation methods were employed to generate the most accurate production forecasts. The predicted power output values (in MWh) were found to be very close to the actual power output values.

Based on the results obtained, the Levenberg-Marquardt (LM) algorithm demonstrated the strongest linear correlation between the actual (target) values and the predicted (output) values during the training process, with an R-value of 0.85724. All three algorithms exhibited an R-value greater than 0.80, indicating an acceptable and robust predictive capability. However, the findings suggest that the LM (Levenberg-Marquardt) algorithm is the most suitable optimization method for solar energy production forecasting, as it yielded the highest performance rate. Based on the overall performance across the entire dataset (All: R), the LM (Levenberg-Marquardt) algorithm emerges as the best general predictive model, achieving the highest overall accuracy ($R = 0.85352$).

However, if the reliability of the model's performance on new, unseen data is the primary concern, then BR may be the preferred choice. If the objective is to find a model that fits the existing dataset optimally and learns rapidly, LM is more suitable. While SCG offers the potential to achieve the lowest error, one must remain cautious regarding the risk of overfitting.

## ACKNOWLEDGMENT

**M. Bulut,** received his bachelor’s degree in Electrical and Electronics Engineering from Anadolu University in 1993, followed by a master’s degree in the same field from Dumlupınar University and a Ph.D. in Electrical Engineering from Yıldız Technical University in 2001. Throughout his career, he served as a Research Assistant in the Department of Electrical and Electronics Engineering at Dumlupınar University (1993–1998), an Automation Engineer at Eti Silver Corp (1998–2003), and as both Technical Control and Laboratories Operations Manager and R&D Manager at Elekticity Generation Corp (EUAS) in 2003. In 2013, he was appointed to the Nuclear Power Plants Department, where he led the development efforts for the Sinop Nuclear Power Plant project. He currently serves as an Advisor to the General Manager at EUAS. Between 2019 and 2021, he was a member of the Advisory Board for the Electrical and Electronics Technologies Group (ELOTEG) at TÜBİTAK-TEYDEB. Furthermore, he represents Turkey as a member of the G&E Committee at EURELECTRIC under the Turkish Electricity Industry Association (TESAB). His areas of expertise include electrical energy and power systems, renewable energy sources, and artificial intelligence.